\documentclass[journal]{IEEEtran}
\usepackage{amsmath,amsfonts,amssymb}
\usepackage{algpseudocode}
\usepackage{algorithm}
\usepackage{array}
\usepackage{booktabs}
\usepackage[caption=false,font=normalsize,labelfont=sf,textfont=sf]{subfig}
\usepackage{textcomp}
\usepackage{stfloats}
\usepackage{url}
\usepackage{verbatim}
\usepackage{graphicx}
\usepackage{cite}
\usepackage{soul, color, xcolor}

\usepackage{pifont}
\newcommand{\cmark}{\ding{51}}
\newcommand{\xmark}{\ding{55}}
\newcommand{\safeincludegraphics}[2][]{%
\IfFileExists{#2}{\includegraphics[#1]{#2}}{}%
}
\newcommand{\ScaleArchitecture}{1.00}

\begin{document}

\title{Sparse Antenna Pattern Reconstruction via Adaptive Template Fitting and Residual Learning}

\author{Yan Liu, Yannan Chen,~\IEEEmembership{Member,~IEEE,}
Hing Cheung So,~\IEEEmembership{Fellow,~IEEE,}
and Lei Huang,~\IEEEmembership{Fellow,~IEEE}
	\thanks{Yan Liu, Yannan Chen, and Lei Huang are with the Key Laboratory of Radio Frequency Heterogeneous Integration, Shenzhen University, Shenzhen, China (e-mail: 2552042003@mails.szu.edu.cn; chenyannan@szu.edu.cn; lhuang@szu.edu.cn).}
\thanks{Hing Cheung So is with the Department of Electrical Engineering, City University of Hong Kong, Hong Kong, China (e-mail: hcso@ee.cityu.edu.hk).}
\thanks{This work was supported by the National Key R\&D Program of China under Grant 2023YFB3905500. \emph{(Corresponding authors: Yannan Chen and Lei Huang.)}}
}%



\maketitle

\begin{abstract}
Accurate reconstruction of antenna radiation patterns from sparse measurements is essential for efficient on-orbit antenna calibration. Rather than directly learning the entire radiation pattern from sparse observations, this paper proposes an observation-adaptive template--residual framework that exploits the available physical knowledge of the antenna. Specifically, a low-dimensional parametric power pattern is constructed from the nominal radiation pattern and fitted to the sparse observations to capture the dominant beam structure. A template-based residual network (TBRNet) is then developed to recover the remaining pattern details by exploiting the spatial dependencies and azimuthal periodicity of the residual field. Numerical results show that, with only 2.05\% of the angular grid observed, TBRNet reduces the mean squared error by 7.88 dB compared with the best-performing baseline in terms of this metric. Moreover, the trained residual predictor generalizes to different array sizes and sampling densities without retraining, highlighting the benefits of combining array-dependent physical modeling with data-driven residual learning.
\end{abstract}


\section{Introduction}

\IEEEPARstart{A}{ccurate} knowledge of antenna radiation patterns is essential for the operation of spaceborne phased-array antennas. Although antenna patterns are characterized through ground testing before launch, structural deformation and variations in element amplitudes and phases can cause the actual patterns to deviate from their nominal designs during operation \cite{brautigam2009,bachmann2010}. Such deviations may alter the beam pointing direction, beamwidth, and sidelobe levels, motivating the need for on-orbit antenna pattern measurement and calibration.

For spaceborne SAR, antenna-pattern estimation has been investigated using distributed targets \cite{shimada1995spaceborne}, while stable point targets have also been employed for low-frequency SAR radiometric calibration and antenna pattern estimation \cite{guccione2018lowfrequency}. Complementary to these target-based approaches, micro- and nanosatellites offer a promising means of measuring antenna radiation patterns in orbit \cite{qiu2022,mittermayer2024}. By exploiting the relative motion between a calibration satellite and the satellite under test, the radiation pattern can be sampled from different observation directions. However, orbital geometry, limited visibility, and mission scheduling restrict the number and distribution of available measurements \cite{chen2026dct}. A fundamental problem in space-based antenna calibration is therefore to reconstruct a two-dimensional radiation pattern from a limited number of directional power measurements.

Sparse antenna pattern reconstruction is challenging due to the heterogeneous spatial structures of radiation patterns. The mainlobe, sidelobes, and nulls exhibit different angular scales and power levels, making it difficult to recover these structures simultaneously from a limited number of measurements. In particular, narrow beams and localized pattern variations may not be adequately sampled. The reconstruction problem becomes more involved when array nonidealities introduce deviations from the nominal pattern. Moreover, changes in array size and beam pointing direction give rise to different pattern structures, posing additional challenges for developing a reconstruction method that can be applied across different array configurations and measurement conditions.

Existing approaches to antenna pattern reconstruction primarily exploit low-dimensional representations or spatial correlations to reduce measurement requirements. Compressed sensing and nonuniform sampling have been investigated for sparse near-field antenna measurements \cite{hofmann2019,bangun2023,zheng2022,chen2024sparse}. For on-orbit pattern reconstruction, a truncated discrete cosine transform (DCT) has been employed in conjunction with optimized sampling to enable low-dimensional coefficient estimation \cite{chen2026dct}. Compact representations combining spherical harmonics and localized Gaussian kernels have also been developed to capture both global and local pattern structures \cite{bjorndahl2026spark}. Gaussian process regression with geometry-aware kernels provides another approach by exploiting spatial correlations over the spherical domain \cite{lindemans2026gp}. These methods offer different means of incorporating prior knowledge into the reconstruction process. Representation-based methods rely on a suitable set of basis functions to characterize the radiation pattern, whereas spatial correlation-based methods infer unobserved values through their statistical relationships with the available measurements. For antenna arrays with known nominal characteristics, the nominal radiation pattern itself provides a valuable prior that can be directly incorporated into reconstruction.

Deep learning provides an alternative by exploiting spatial dependencies learned from training data. Convolutional architectures such as U-Net and Voronoi-CNN provide effective tools for dense prediction and sparse field reconstruction \cite{unet,voronoi}. Neural networks have been applied to antenna near-field measurements for source reconstruction and far-field prediction \cite{peng2025spherical,peng2025dlsrm,lee2025nf2ff}, as well as to radiation pattern reconstruction from orthogonal cuts \cite{dimeo2024ai,jan2025unet3d}. Generative models further enable radiation pattern reconstruction from irregularly distributed measurements \cite{matlab_ai_sparse}. A common approach in learning-based reconstruction is to directly learn a mapping from available observations to the complete spatial field. For antenna pattern reconstruction, however, the learning target contains both the regular structures governed by the nominal antenna characteristics and the variations introduced by array nonidealities. Learning these two components jointly places unnecessary demands on the neural network when the former can already be characterized through physical modeling. This observation motivates us to reconsider the role of neural networks in sparse antenna pattern reconstruction.

The key idea of this work is to separate the reconstruction task into model-based recovery of the dominant pattern structure and data-driven recovery of the remaining deviations. Given a nominal power pattern obtained from analytical antenna modeling or prelaunch characterization, we construct a low-dimensional parametric model to capture systematic variations in beam position and width. Its parameters are estimated directly from sparse observations, yielding an observation-adaptive template that combines physical prior knowledge with information from current measurements. A neural network then reconstructs the residual field from the sparse template-subtracted observations, focusing on pattern variations beyond the parametric model.

This decomposition also enables generalization across different antenna configurations and measurement conditions. Changes in array size or nominal beam pointing direction can be accommodated by updating the physical template, while variations in the number of available observations are handled by fitting the template to the current measurements and providing the corresponding sampling mask to the residual predictor. Consequently, the same trained network can be reused under different reconstruction conditions without retraining. In addition, the residual predictor exploits azimuthal periodicity in feature extraction and structural supervision to preserve spatial adjacency across the azimuthal boundary.

Based on these considerations, we develop a template-based residual network (TBRNet) for sparse antenna pattern reconstruction. Our main contributions  are as follows:

\begin{itemize}
    \item We propose an observation-adaptive template--residual framework that integrates low-dimensional parametric modeling with data-driven reconstruction. A four-parameter family of power patterns is constructed from the nominal radiation pattern, and its parameters are estimated directly from sparse observations. By recovering the dominant pattern structure through physical template fitting, the proposed framework reformulates full-pattern reconstruction as a residual learning problem.

    \item We develop a residual prediction network that exploits the periodic structure of the angular domain. The network reconstructs the complete residual field from sparse template-subtracted observations and their sampling mask. Azimuth-periodic convolutions and multi-scale structural supervision are employed to preserve spatial dependencies across the azimuthal boundary.

    \item Through numerical experiments, we demonstrate that TBRNet achieves higher reconstruction accuracy than the evaluated conventional and learning-based methods. The proposed framework maintains high reconstruction accuracy across different array sizes and outperforms competing methods over a wide range of sampling densities, without retraining the residual predictor.
\end{itemize}

The remainder of this paper is organized as follows. Section \ref{sec:problem} formulates the sparse antenna pattern reconstruction problem. Section \ref{sec:method} presents the observation-adaptive template--residual framework, including physical template fitting, topology-aware residual prediction, and the training objective. Section \ref{sec:experiments} presents the experimental setup and results. Finally, Section \ref{sec:conclusion} concludes the paper.

\emph{Notation:} Here and throughout, bold lower-case letters represent vectors while bold upper-case letters represent matrices. For a matrix $\mathbf{A}$, $\mathbf{A}^{\top}$ is its transpose, and $\|\mathbf{A}\|_F$ is its Frobenius norm. For a vector $\mathbf{a}$, $\mathbf{a}^{\top}$ is its transpose. The set of real numbers and the set of nonnegative numbers are denoted by $\mathbb{R}$ and $\mathbb{R}_{+}$, respectively. For a finite set $\Omega$, $|\Omega|$ denotes its cardinality. The symbol $\odot$ represents element-wise multiplication. A hat over a variable indicates an estimated or reconstructed quantity.

\section{Problem Formulation}
\label{sec:problem}
Let $\theta$ and $\phi$ denote the off-axis angle and azimuth angle, respectively. The two-dimensional angular domain is discretized into $M_\theta$ points along $\theta$ and $M_\phi$ points along $\phi$, resulting in a total of $N=M_\theta M_\phi$ grid points.  In on-orbit antenna measurements, the received power is affected by propagation and receiver-related factors, which can be compensated for through appropriate calibration procedures \cite{wang2024gps}. After such compensation, let $\mathbf{P}\in\mathbb{R}_{+}^{M_\theta\times M_\phi}$ denote the antenna power pattern sampled over the angular grid, where $P_{i,j}$ represents the power at the corresponding angular location. In this work, we focus on reconstructing the normalized antenna power pattern, with each power value expressed relative to the peak power over the angular grid:
\begin{equation}
\mathbf{G}=\frac{\mathbf{P}}{\max_{i,j}P_{i,j}}\in[0,1]^{M_\theta\times M_\phi}.
\label{eq:pattern_normalization}
\end{equation}

In practice, orbital geometry and mission constraints limit the number of available observations. Let $\Omega$ denote the set of observed grid locations, where $|\Omega|=N_s\ll N$. To explicitly identify the locations of the available observations on the angular grid, we introduce a binary sampling mask $\mathbf{M}\in\{0,1\}^{M_\theta\times M_\phi}$, defined as

\begin{equation}
M_{i,j}=
\begin{cases}
1, & (i,j)\in\Omega,\\
0, & \text{otherwise}.
\end{cases}
\label{eq:mask}
\end{equation}
The sparse observation matrix is then expressed as
\begin{equation}
\mathbf{Y}=\mathbf{M}\odot(\mathbf{G}+\boldsymbol{\mathcal{N}}),
\label{eq:measurement_model}
\end{equation}
where $\boldsymbol{\mathcal{N}}$ denotes the measurement noise matrix and $\odot$ represents element-wise multiplication. The sampling mask identifies the observed locations and distinguishes missing measurements from valid zero-valued entries. Given the sparse observations $\mathbf{Y}$ and their sampling mask $\mathbf{M}$, together with the known array geometry and nominal beam pointing direction, the objective is to reconstruct the complete normalized radiation pattern $\widehat{\mathbf{G}}\in\mathbb{R}^{M_\theta\times M_\phi}$.

\section{Observation-Adaptive Template--Residual Reconstruction}
\label{sec:method}
\subsection{Framework Overview}

\begin{figure*}[!t]
    \centering
\safeincludegraphics[width=\ScaleArchitecture\textwidth]{./Figures/OriginFigs/tbrnet_framework-eps-converted-to.pdf}
    \caption{Overview of the proposed observation-adaptive template--residual reconstruction framework.}
    \label{Fig:TBRNet-WholeWork}
\end{figure*}

Rather than directly reconstructing the entire radiation pattern from sparse observations, we decompose the reconstruction task into physical template fitting and residual prediction. The former exploits the known array information to capture the dominant pattern structure, while the latter recovers the remaining deviations from the fitted template.

The proposed framework is illustrated in Fig.~\ref{Fig:TBRNet-WholeWork}. Given the array geometry and nominal beam pointing direction, we first construct a nominal radiation pattern and adapt it to the available sparse observations, yielding a physical template $\widehat{\mathbf{T}}$. The template values at the observed locations are then subtracted from the sparse observations $\mathbf{Y}$. Together with the sampling mask $\mathbf{M}$, the resulting sparse residuals are fed into TBRNet to predict the complete residual field $\widehat{\mathbf{R}}$. The reconstructed radiation pattern is given by
\begin{align}
    \widehat{\mathbf{G}} &= \widehat{\mathbf{T}}+\widehat{\mathbf{R}} \label{eq:main_decomposition}\\
    &= \widehat{\mathbf{T}}+\mathcal{F}_{\mathrm{TBRNet}}\left(\mathbf{Y}-\mathbf{M}\odot\widehat{\mathbf{T}},\mathbf{M}\right), \label{eq:adaptive_decomposition}
\end{align}
where $\mathcal{F}_{\mathrm{TBRNet}}(\cdot,\cdot)$ denotes the residual prediction network.

\subsection{Observation-Adaptive Physical Template Fitting}

The first stage of the proposed framework aims to recover the dominant structure of the antenna power pattern through low-dimensional parametric modeling. Let $T_0$ denote a nominal power pattern, which can be obtained from an analytical antenna model or prelaunch antenna characterization. Rather than directly using the nominal pattern as a fixed template, we introduce a parameterized model that adapts its shape to the available sparse observations.

To characterize variations in beam position and width, we use the direction cosines
\begin{equation}
    \begin{cases}
        u=\sin\theta\cos\phi,\\
        v=\sin\theta\sin\phi.
    \end{cases}
    \label{eq:u-v definition}
\end{equation}
Starting from the nominal power pattern $T_0(u,v)$, we construct a family of parameterized power patterns as
\begin{equation}
    T_{\boldsymbol{\eta}}(u,v)=T_0\left(\frac{u-\Delta u}{s_u},\frac{v-\Delta v}{s_v}\right),
    \label{Warped-Template}
\end{equation}
where $\boldsymbol{\eta}=[\Delta u,\Delta v,s_u,s_v]^\top$ consists of two translation parameters $\Delta u$ and $\Delta v$ and two positive scaling parameters $s_u$ and $s_v$. These four parameters jointly characterize variations in the beam position and width along the two direction-cosine axes while preserving the underlying structure of the nominal pattern. Setting $\boldsymbol{\eta}=[0,0,1,1]^\top$ recovers the nominal pattern.

To determine the parameterized pattern that best fits the available observations, we formulate the following nonlinear least-squares problem:
\begin{equation}
    \widehat{\boldsymbol{\eta}}=
    \underset{\boldsymbol{\eta}_L\leq\boldsymbol{\eta}\leq\boldsymbol{\eta}_U}{\arg\min}
    \frac{1}{2}\sum_{(i,j)\in\Omega}
    \left[Y_{i,j}-T_{\boldsymbol{\eta}}(u_{i,j},v_{i,j})\right]^2,
    \label{eq:template_fitting}
\end{equation}
where $(u_{i,j},v_{i,j})$ denotes the direction cosines corresponding to the $(i,j)$th angular grid point, and $\boldsymbol{\eta}_L$ and $\boldsymbol{\eta}_U$ specify the lower and upper bounds of the parameters, respectively. We solve this problem using the trust-region-reflective (TRF) algorithm, initialized at $\boldsymbol{\eta}^{(0)}=[0,0,1,1]^\top$.

Once the four deformation parameters have been estimated from the sparse observations, the observation-adaptive physical template $\widehat{\mathbf{T}}$ is constructed by evaluating the fitted parametric power pattern at every location of the angular grid:
\begin{equation}
    \widehat{T}_{i,j}=T_{\widehat{\boldsymbol{\eta}}}(u_{i,j},v_{i,j}),
    \label{eq:fitted_template}
\end{equation}
for $i=1,\ldots,M_\theta$ and $j=1,\ldots,M_\phi$. In this way, the dominant structure of the entire power pattern can be approximated by estimating only four parameters from sparse observations.

For the uniform planar arrays (UPAs) considered in this work, the nominal power pattern can be constructed analytically from the known array geometry and nominal beam pointing direction. Consider a UPA consisting of $L=M_xM_y$ elements, where $M_x$ and $M_y$ denote the numbers of elements along the $x$- and $y$-axes, respectively. Let $(x_\ell,y_\ell)$ denote the nominal position of the $\ell$th element and $(u_0,v_0)$ denote the nominal beam pointing direction in the direction-cosine domain. Under uniform-amplitude excitation with ideal phase steering, the normalized nominal power pattern is given by
\begin{equation}
    T_0(u,v)=\frac{1}{L^2}\left|\sum_{\ell=1}^{L}e^{\mathrm{j}k_0[x_\ell(u-u_0)+y_\ell(v-v_0)]}\right|^2,
    \label{eq:nominal_power}
\end{equation}
where $k_0=2\pi/\lambda$ is the wavenumber and $\lambda$ is the wavelength. The translation and scaling operations in \eqref{Warped-Template} also have physical interpretations in this array model: a linear phase variation across the array induces a translation of the radiation pattern, while uniform scaling of the array geometry under fixed excitation weights induces a corresponding scaling of the pattern. The proposed parameterization thus provides a compact representation of physically meaningful pattern variations without requiring element-level error estimation.

\subsection{Topology-Aware Residual Prediction}

Having obtained the observation-adaptive physical template $\widehat{\mathbf{T}}$, we now focus on recovering the pattern details that cannot be represented by the low-dimensional parametric model. To this end, we define the residual field as the difference between the actual power pattern and the fitted physical template:
\begin{equation}
    \mathbf{R}=\mathbf{G}-\widehat{\mathbf{T}}.
    \label{eq:full_residual}
\end{equation}
Subtracting the fitted template from the sparse observations at the sampled locations yields
\begin{align}
    \mathbf{R}_{\Omega}
    &=\mathbf{Y}-\mathbf{M}\odot\widehat{\mathbf{T}}\nonumber\\
    &=\mathbf{M}\odot(\mathbf{R}+\boldsymbol{\mathcal{N}}),
    \label{eq:sparse_residual}
\end{align}
where the second equality follows from \eqref{eq:measurement_model}. The original sparse pattern reconstruction problem is thus reformulated as the recovery of $\mathbf{R}$ from its sparse and noisy observations $\mathbf{R}_{\Omega}$. Since the dominant pattern structure has already been incorporated into the fitted physical template, the network can concentrate on recovering the remaining deviations, including local variations in the sidelobes and null regions, rather than learning the entire radiation pattern.

We concatenate $\mathbf{R}_{\Omega}$ and $\mathbf{M}$ as a two-channel input to the residual prediction network, where the sampling mask distinguishes unobserved locations from valid zero-valued residual observations. The complete residual field is estimated as
\begin{equation}
    \widehat{\mathbf{R}}=\mathcal{F}_{\mathrm{TBRNet}}(\mathbf{R}_{\Omega},\mathbf{M}).
    \label{eq:tbrnet_prediction}
\end{equation}
The network architecture is shown in Fig.~\ref{Fig:TBRNetArchitecture} and detailed below.

\begin{figure*}[!t]
    \centering
    \safeincludegraphics[width=\ScaleArchitecture\textwidth]{./Figures/OriginFigs/TBRNet_Architecture-eps-converted-to.pdf}
    \caption{Architecture of TBRNet with an azimuth-periodic convolutional backbone, a channel attention module, and a residual prediction head.}
    \label{Fig:TBRNetArchitecture}
\end{figure*}

\subsubsection{Azimuth-Periodic Feature Extraction}

Unlike conventional images, antenna radiation patterns possess an inherent periodic structure along the azimuth dimension. In particular, the first and last columns of a pattern represented over $\phi\in[0,2\pi)$ are adjacent in the angular domain. To preserve this adjacency during feature extraction, we employ azimuth-periodic convolution ($\phi$P-Conv), which applies circular padding along $\phi$ and zero padding along $\theta$.

For a feature map $\mathbf{F}^{(c)}\in\mathbb{R}^{M_\theta\times M_\phi}$ in channel $c$, a $7\times7$ convolutional kernel requires three additional columns on either side of the feature map along the azimuth dimension. These columns are obtained through circular padding as follows:
\begin{equation}
    \widetilde{\mathbf{F}}^{(c)}=
    \left[
        \mathbf{F}^{(c)}_{:,M_\phi-2:M_\phi}
        \;\middle|\;
        \mathbf{F}^{(c)}
        \;\middle|\;
        \mathbf{F}^{(c)}_{:,1:3}
    \right],
    \label{eq:phi_periodic_padding}
\end{equation}
where $\mathbf{F}^{(c)}_{:,a:b}$ denotes columns $a$ through $b$ of the feature map. This operation allows convolutional kernels to extract features across the azimuthal boundary, preserving the periodic spatial dependencies of the radiation pattern.

To capture spatial dependencies among sparsely distributed observations, we construct a multi-stage convolutional backbone using $7\times7$ kernels. As shown in Fig.~\ref{Fig:TBRNetArchitecture}, the backbone progressively expands the number of feature channels from 2 to 32, 64, and 225, with two residual blocks at each of the first two feature widths and three residual blocks at the final width. Each residual block consists of two $\phi$P-Conv layers with batch normalization, Mish activation, and an identity shortcut. All stages preserve the angular grid resolution.

The deepest convolutional path contains 17 spatial convolutional layers, resulting in a theoretical receptive field of $103\times103$, compared with $35\times35$ when using $3\times3$ kernels at the same depth. The enlarged receptive field enables the network to exploit spatial information over a wider angular neighborhood without spatial downsampling.

\subsubsection{Channel Attention and Residual Prediction}

Let $\mathbf{F}\in\mathbb{R}^{C\times M_\theta\times M_\phi}$ denote the output features of the convolutional backbone, where $C$ is the number of feature channels. To adaptively combine the extracted features, we employ a channel attention module. Global average pooling is applied to obtain a channel descriptor $\mathbf{z}\in\mathbb{R}^{C}$, whose $c$th entry is given by
\begin{equation}
    z_c=\frac{1}{M_\theta M_\phi}\sum_{i=1}^{M_\theta}\sum_{j=1}^{M_\phi}F_{c,i,j}.
    \label{eq:channel_squeeze}
\end{equation}
The channel weights are then generated as
\begin{equation}
    \boldsymbol{\alpha}=\sigma\left(\mathbf{W}_2\operatorname{Mish}(\mathbf{W}_1\mathbf{z})\right),
    \label{eq:channel_attention}
\end{equation}
where $\mathbf{W}_1$ and $\mathbf{W}_2$ denote the learnable channel transformations, and $\sigma(\cdot)$ is the sigmoid function. The feature channels are reweighted according to
\begin{equation}
    \widetilde{F}_{c,i,j}=\alpha_c F_{c,i,j}.
    \label{eq:channel_attention_val}
\end{equation}
Finally, a $1\times1$ convolution maps the reweighted features to the single-channel residual field $\widehat{\mathbf{R}}$. The reconstructed radiation pattern is obtained by combining the dominant pattern structure represented by $\widehat{\mathbf{T}}$ with the remaining pattern variations predicted by $\widehat{\mathbf{R}}$, as specified in \eqref{eq:main_decomposition}.

\subsection{Training Objective}

Since the reconstructed radiation pattern is obtained by adding the predicted residual to the fitted physical template, it follows from \eqref{eq:main_decomposition} and \eqref{eq:full_residual} that $\widehat{\mathbf{G}}-\mathbf{G}=\widehat{\mathbf{R}}-\mathbf{R}$. Therefore, minimizing the residual prediction error is equivalent to minimizing the radiation pattern reconstruction error. We define the full-field reconstruction loss as
\begin{equation}
    \mathcal{L}_{\mathrm{field}}=\frac{1}{N}\|\widehat{\mathbf{R}}-\mathbf{R}\|_F^2.
    \label{eq:field_loss}
\end{equation}

Since the sampled locations provide direct information about the radiation pattern, we place additional emphasis on the reconstruction accuracy at these locations. This is achieved by introducing a sampling-point loss that evaluates the residual prediction errors over the observation set:
\begin{equation}
    \mathcal{L}_{\mathrm{sample}}=\frac{1}{N_s}\|\mathbf{M}\odot(\widehat{\mathbf{R}}-\mathbf{R})\|_F^2.
    \label{eq:sample_loss}
\end{equation}

While the above losses measure pointwise reconstruction errors, antenna radiation patterns exhibit spatial structures at different angular scales. To encourage the recovery of these structures, we introduce an azimuth-periodic multi-scale structural loss based on the structural similarity index (SSIM). Since the residual field contains both positive and negative values, we first apply min--max normalization to map the residual values into a common nonnegative range before evaluating their spatial structures:
\begin{equation}
    \operatorname{Norm}(\mathbf{R})=\frac{\mathbf{R}-\min(\mathbf{R})}{\max(\mathbf{R})-\min(\mathbf{R})+\varepsilon},
    \label{eq:residual_normalization}
\end{equation}
where $\varepsilon$ is a small positive constant for numerical stability. The predicted and true residual fields are normalized independently to emphasize their relative spatial structures.

Let $\mathcal{D}_s(\cdot)$ denote the downsampling operation at scale $s$, with $\mathcal{D}_1(\cdot)$ being the identity mapping. The multi-scale structural loss is defined as
\begin{equation}
    \mathcal{L}_{\mathrm{struct}}=\sum_{s=1}^{S}\alpha_s\left[1-\operatorname{SSIM}_{\phi}(\widehat{\mathbf{R}}_s,\mathbf{R}_s)\right],
    \label{eq:structural_loss}
\end{equation}
where
\begin{equation}
    \begin{aligned}
        \widehat{\mathbf{R}}_s&=\mathcal{D}_s(\operatorname{Norm}(\widehat{\mathbf{R}})),\\
        \mathbf{R}_s&=\mathcal{D}_s(\operatorname{Norm}(\mathbf{R})),
    \end{aligned}
\end{equation}
$S$ is the number of scales, and $\alpha_s$ is the weight associated with scale $s$. Here, $\operatorname{SSIM}_{\phi}(\cdot,\cdot)$ computes local structural similarity using circular padding along the azimuth dimension, preserving spatial adjacency across the azimuthal boundary.

The overall training objective is given by
\begin{equation}
    \mathcal{L}=\lambda_{\mathrm{f}}\mathcal{L}_{\mathrm{field}}+\lambda_{\mathrm{s}}\mathcal{L}_{\mathrm{sample}}+\lambda_{\mathrm{m}}\mathcal{L}_{\mathrm{struct}},
    \label{eq:total_loss}
\end{equation}
where $\lambda_{\mathrm{f}}$, $\lambda_{\mathrm{s}}$, and $\lambda_{\mathrm{m}}$ are the weighting coefficients that control the relative importance of full-field reconstruction, sampling-point accuracy, and multi-scale structural similarity, respectively.

\section{Experiments}
\label{sec:experiments}
\subsection{Experimental Setup and Evaluation Metrics}

\subsubsection{Data Generation and Sampling}

The experiments are conducted using uniform planar arrays (UPAs). Unless otherwise specified, the default array consists of $10\times10$ elements with an interelement spacing of $0.5\lambda$ along both dimensions. The radiation patterns are represented on a two-dimensional angular grid with $M_\theta\times M_\phi=61\times180$, where $\theta\in[0^\circ,60^\circ]$ with a $1^\circ$ interval and $\phi\in[0^\circ,360^\circ)$ with a $2^\circ$ interval. Each complete pattern therefore contains $N=10,980$ grid points. The default number of sparse observations is $N_s=225$, corresponding to approximately $2.05\%$ of the complete angular grid. For each radiation pattern, the observation locations are selected uniformly at random from the complete angular grid without replacement.

To simulate deviations from nominal radiation pattern, we introduce random amplitude and phase perturbations into the ideal element excitations. Specifically, the perturbed complex excitation weight of the $n$th antenna element is modeled as
\begin{equation}
w_n=w_n^{(0)}(1+\epsilon_{a,n})\exp(\mathrm{j}\epsilon_{\varphi,n}),
\end{equation}
where $w_n^{(0)}=\exp[-\mathrm{j}k_0(x_nu_0+y_nv_0)]$ denotes the ideal excitation weight of the $n$th element, and $\epsilon_{a,n}\sim\mathcal{N}(0,0.5^2)$ and $\epsilon_{\varphi,n}\sim\mathcal{N}(0,0.5^2)$ are independently generated amplitude and phase perturbations, respectively. The complete power pattern is calculated from the perturbed excitations and normalized by its maximum value over the angular grid. Gaussian measurement noise with a standard deviation of $10^{-4}$ is then added to the sampled normalized linear power values.

The nominal beam directions are randomly generated with $\theta_0\in[0^\circ,60^\circ]$ and $\phi_0\in[0^\circ,360^\circ)$. A dataset containing 6,000 radiation patterns is generated, with 4,000 samples for training, 1,000 for validation, and 1,000 for independent testing. Unless stated otherwise, results are averaged over 1,000 test samples.

\subsubsection{Implementation Details}

The four-parameter template fitting is performed using the TRF algorithm. The translation parameters are bounded by $\Delta u,\Delta v\in[-0.03,0.03]$, while the scaling parameters satisfy $s_u,s_v\in[0.975,1.025]$. The initial estimate is $\boldsymbol{\eta}^{(0)}=[0,0,1,1]^\top$. The maximum number of function evaluations is set to 120. The termination criteria are based on changes in the objective function, updates of the deformation parameters, and first-order optimality, with all three tolerances set to $10^{-9}$.

For TBRNet, the base channel width is 32, the bottleneck contains $C=225$ feature channels, and the channel reduction ratio in the attention module is 8. The bottleneck width is fixed independently of the number of available observations. The network is trained using AdamW with an initial learning rate of $10^{-3}$, a weight decay of $10^{-4}$, and a batch size of 8 for a maximum of 100 epochs. A ReduceLROnPlateau scheduler reduces the learning rate by a factor of 0.5 when the validation loss does not improve for 10 consecutive epochs, with a minimum learning rate of $10^{-12}$. The gradient norm clipping threshold is set to 5.0, and early stopping is applied with a patience of 18 epochs.

The weights of the full-field MSE, sampling-point MSE, and structural loss are set to $\lambda_{\mathrm{f}}=0.6$, $\lambda_{\mathrm{s}}=0.1$, and $\lambda_{\mathrm{m}}=0.3$, respectively. The structural loss uses three scales with weights $\alpha_1=0.5$, $\alpha_2=0.3$, and $\alpha_3=0.2$. At each scale, a $7\times7$ SSIM window is employed, and successive scales are obtained through $2\times2$ average pooling with a stride of 2.

\subsubsection{Evaluation Metrics}

The reconstruction performance is evaluated using the mean squared error (MSE) and structural similarity index (SSIM). For a ground-truth pattern $\mathbf{G}$ and its reconstruction $\widehat{\mathbf{G}}$, the MSE is defined as
\begin{equation}
\mathrm{MSE}=\frac{1}{M_\theta M_\phi}\sum_{i=1}^{M_\theta}\sum_{j=1}^{M_\phi}(\widehat{G}_{i,j}-G_{i,j})^2.
\label{eq:eval_mse}
\end{equation}
For each test pattern, the MSE is converted into decibels as
\begin{equation}
\mathrm{MSE}_{\mathrm{dB}}=10\log_{10}(\mathrm{MSE}).
\label{eq:eval_mse_db}
\end{equation}
The reported mean MSE (dB) is calculated by averaging the per-sample MSE values in decibels over the test set. A lower MSE (dB) indicates more accurate reconstruction.

SSIM evaluates the structural similarity between the reconstructed and ground-truth patterns by comparing their local means, variances, and covariance. For a local window of the two-dimensional radiation pattern, SSIM is defined as
\begin{equation}
\mathrm{SSIM}=
\frac{(2\mu_{\widehat{G}}\mu_G+C_1)(2\sigma_{\widehat{G}G}+C_2)}
{(\mu_{\widehat{G}}^2+\mu_G^2+C_1)(\sigma_{\widehat{G}}^2+\sigma_G^2+C_2)},
\label{eq:eval_ssim}
\end{equation}
where $\mu_{\widehat{G}}$ and $\mu_G$ denote local means, $\sigma_{\widehat{G}}^2$ and $\sigma_G^2$ denote local variances, $\sigma_{\widehat{G}G}$ denotes the local covariance, and $C_1$ and $C_2$ are stabilization constants. SSIM is computed over the complete two-dimensional pattern using a data range of $\max(\mathbf{G})-\min(\mathbf{G})$. The reported SSIM values are expressed as percentages. Unlike the azimuth-periodic structural loss used for network training, the evaluation uses conventional single-scale SSIM without periodic boundary handling.

\subsection{Comparison with Existing Reconstruction Methods}

To evaluate the reconstruction performance of TBRNet, we compare it with four representative methods covering conventional reconstruction and learning-based approaches. The compared methods are summarized as follows:

\begin{itemize}
    \item \textbf{Geometric + GPR:} This method employs a spherical geometric Mat\'ern kernel based on a truncated Laplace--Beltrami spectral expansion \cite{lindemans2026gp}. The maximum spectral degree is set to 40, with a smoothness parameter of $\nu=2.5$ and a unit signal variance. A nugget parameter of $10^{-8}$ is used for numerical stability. The kernel length scale is optimized by maximizing the log marginal likelihood using L-BFGS-B, with an initial value of 0.2 and bounds of $[0.015,3.0]$.

    \item \textbf{U-Net:} U-Net \cite{unet} employs an encoder--decoder architecture with convolutional blocks and skip connections. Its two-channel input consists of the sparse observation map and the corresponding sampling mask, and the network directly predicts the complete radiation pattern.

    \item \textbf{Voronoi-CNN:} This method \cite{voronoi} first constructs a dense input map through nearest-neighbor Voronoi interpolation of the sparse observations in the $(u,v)$ domain. The interpolated map and sampling mask are then jointly fed into a convolutional neural network for reconstruction.

    \item \textbf{MATLAB \texttt{patternFromAI}:} This method uses the irregular sparse-measurement reconstruction interface provided in MATLAB R2026b. The measurement locations are converted to azimuth--elevation coordinates, and 25 reverse diffusion steps are used.
\end{itemize}

\begin{figure*}[!t]
    \centering
    \includegraphics[width=0.75\linewidth]{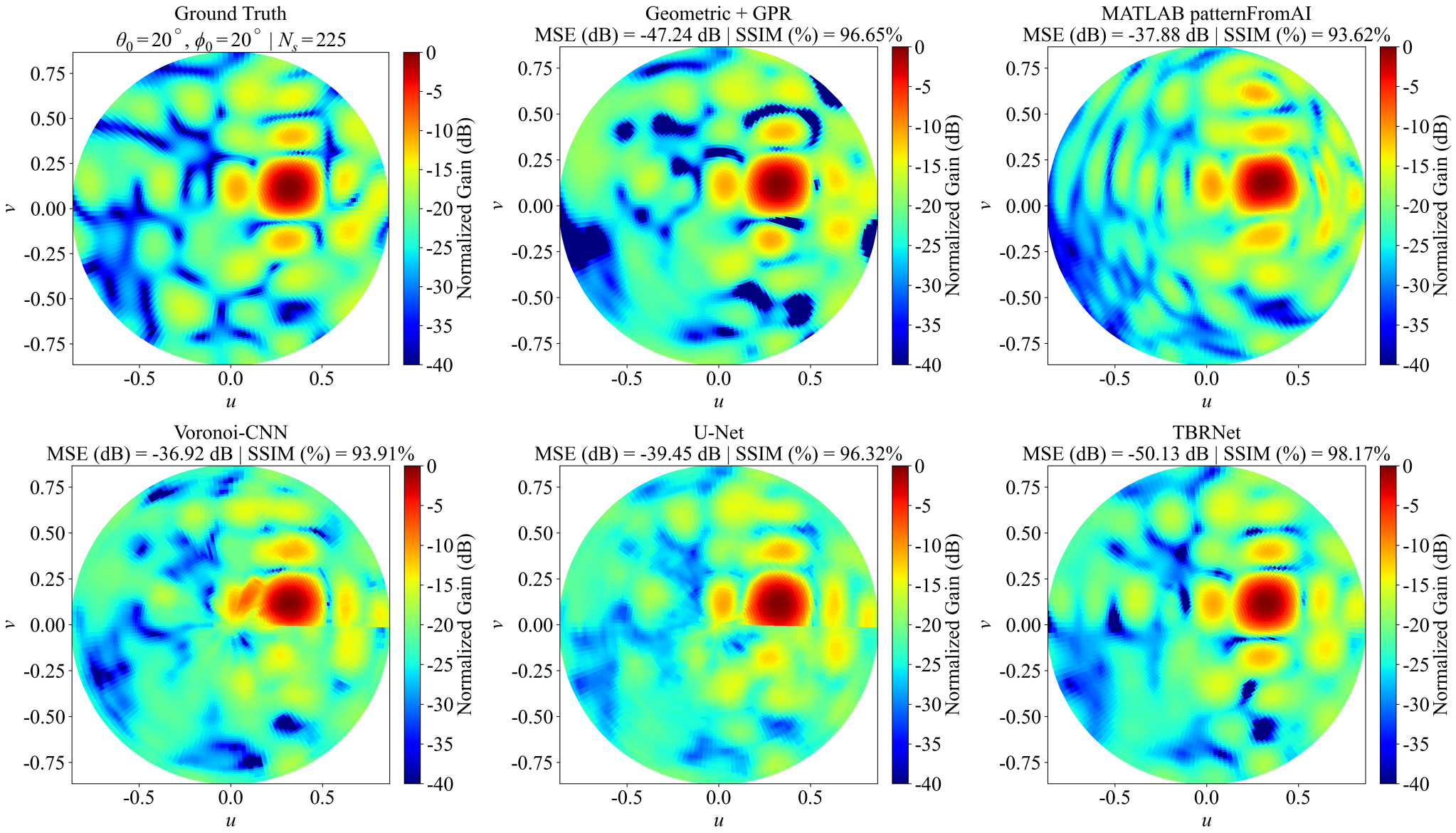}
    \caption{Representative antenna pattern reconstructions obtained by different methods for a test sample with $N_s=225$ observations.}
    \label{Fig:MethodComparison}
\end{figure*}

All methods are evaluated on the same independent test set. For each test pattern, they share the same sparse observation locations and measured values, with preprocessing adapted to their respective input requirements. U-Net, Voronoi-CNN, and TBRNet are trained using the same training and validation sets with identical optimizer configurations and training hyperparameters. The MATLAB \texttt{patternFromAI} method uses its officially provided pretrained model. TBRNet additionally exploits the nominal array geometry and beam pointing direction to construct its observation-adaptive physical template. Unless otherwise specified, each method is evaluated using $N_s=225$ sparse power measurements, corresponding to approximately $2.05\%$ of the complete angular grid.

\begin{table}[!t]
    \centering
    \caption{Comparison of sparse antenna pattern reconstruction methods with $N_s=225$ observations.}
    \label{tab:main_comparison}
    \begin{tabular}{lcc}
        \toprule
        Method & MSE (dB) & SSIM (\%)\\
        \midrule
        Geometric + GPR & -41.17 & 94.52\\
        U-Net & -40.06 & 96.46\\
        Voronoi-CNN & -39.73 & 95.15\\
        MATLAB \texttt{patternFromAI} & -31.03 & 90.36\\
        \textbf{TBRNet (Ours)} & \textbf{-49.05} & \textbf{97.92}\\
        \bottomrule
    \end{tabular}
\end{table}

Table~\ref{tab:main_comparison} summarizes the average reconstruction performance of all methods. TBRNet achieves the best performance in terms of both MSE and SSIM, with an average MSE of $-49.05$ dB and an SSIM of $97.92\%$. Among the competing methods, Geometric + GPR achieves the lowest MSE of $-41.17$ dB, while U-Net obtains the highest SSIM of $96.46\%$. Compared with these respective best-performing baselines, TBRNet reduces the average MSE by 7.88 dB and improves SSIM by 1.46 percentage points. These results demonstrate the effectiveness of combining observation-adaptive physical template fitting with residual learning for sparse antenna pattern reconstruction.

To further examine the consistency of reconstruction performance across individual test patterns, Table~\ref{tab:statistical_comparison} reports the 5th-percentile, median, and 95th-percentile MSE values in decibels. TBRNet achieves the lowest MSE across all three percentiles, with values of $-52.59$, $-49.67$, and $-46.00$ dB, respectively. In particular, its 95th-percentile MSE remains lower than the median MSE of every competing method, indicating that its reconstruction advantage is maintained even for relatively challenging test patterns.

\begin{table}[!t]
    \centering
    \caption{Distribution of per-sample reconstruction MSE (dB).}
    \label{tab:statistical_comparison}
    \begin{tabular}{lccc}
        \toprule
        Method & 5th Perc. & Median & 95th Perc.\\
        \midrule
        Geometric + GPR & -47.60 & -43.86 & -36.77\\
        U-Net & -44.99 & -41.54 & -36.55\\
        Voronoi-CNN & -43.49 & -41.01 & -36.33\\
        MATLAB \texttt{patternFromAI} & -36.88 & -31.05 & -25.32\\
        \textbf{TBRNet (Ours)} & \textbf{-52.59} & \textbf{-49.67} & \textbf{-46.00}\\
        \bottomrule
    \end{tabular}
\end{table}

Fig.~\ref{Fig:MethodComparison} presents representative reconstruction results for a test pattern with $N_s=225$ observations. Geometric + GPR reconstructs the dominant mainlobe and several major sidelobes, while some localized pattern features remain smoothed or distorted. MATLAB \texttt{patternFromAI} also captures the mainlobe structure, with noticeable discrepancies in the spatial distributions of weaker sidelobes and low-gain regions. U-Net and Voronoi-CNN recover the overall pattern structure, but some local gain variations and narrow nulls are not accurately represented. In comparison, TBRNet achieves closer agreement with the ground truth in both the dominant beam structure and the surrounding pattern details. In particular, the observation-adaptive physical template provides a structured representation of the radiation pattern, while residual learning further improves the recovery of local gain variations and low-gain regions across the angular domain.

\subsection{Ablation Studies}

We conduct ablation studies to examine the contributions of the physical template, observation-adaptive fitting, azimuth-periodic convolution, and different loss components.

\subsubsection{Effect of Physical Templates and Periodic Convolution}

We consider three template configurations: no physical template, the nominal physical template, and the observation-adaptive physical template. Without a physical template, the network directly predicts the complete radiation pattern. The other two configurations instead predict the residual field relative to their corresponding templates. For each configuration, we compare standard convolution with azimuth-periodic convolution. To isolate the effects of the physical template and convolutional boundary treatment, all variants employ the same underlying network architecture and the same weighting coefficients for the three loss components, with only the template configuration and convolutional boundary treatment being varied.

\begin{figure}[t!]
    \centering
    \includegraphics[width=0.9\linewidth]{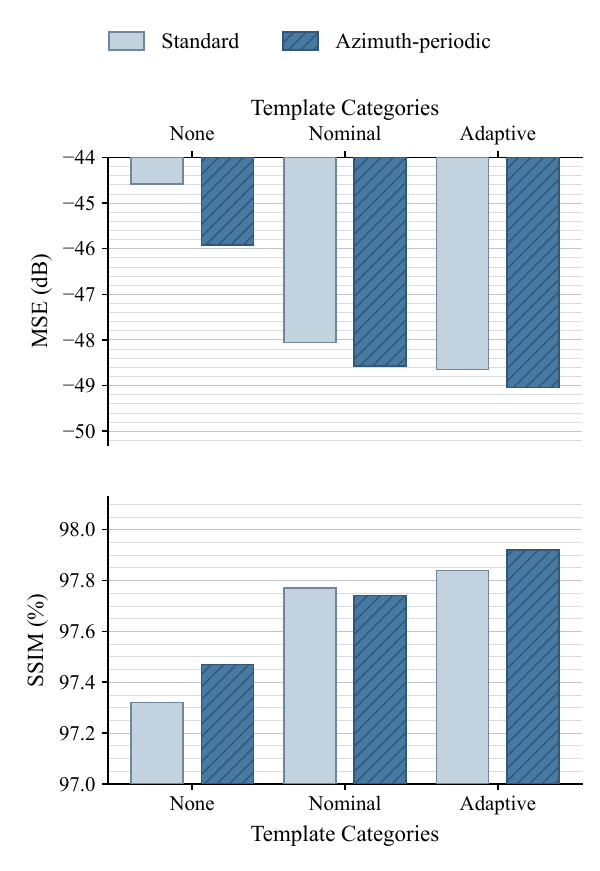}
    \caption{Effects of physical template configurations and convolutional boundary treatments on reconstruction performance. }
    \label{Fig:ModuleAblation}
\end{figure}

As shown in Fig.~\ref{Fig:ModuleAblation}, introducing the nominal physical template reduces the reconstruction MSE by 3.48 dB and 2.65 dB with standard and azimuth-periodic convolutions, respectively. Adapting the physical template to the sparse observations further reduces the MSE by 0.59 dB and 0.48 dB, respectively. Notably, these improvements are achieved without increasing the capacity of the residual prediction network, highlighting the importance of selecting an appropriate learning target for sparse antenna pattern reconstruction rather than relying solely on the representation capacity of the neural network.

Azimuth-periodic convolution consistently reduces the MSE across all three template configurations, with gains ranging from 0.40 to 1.34 dB. This demonstrates the benefit of exploiting the periodic adjacency of the angular domain during feature extraction. Combining observation-adaptive template fitting with azimuth-periodic convolution achieves the best reconstruction performance in terms of both MSE and SSIM, reducing the MSE by 4.47 dB and improving SSIM by 0.60 percentage points compared with direct regression using standard convolution. These results highlight the complementary roles of physical modeling and topology-aware residual learning in sparse antenna pattern reconstruction.

\subsubsection{Effect of Training Loss Components}

We further investigate the contributions of the three loss components introduced in Section~III-D. All configurations employ the observation-adaptive physical template and azimuth-periodic convolutions, while the loss components and their weights are varied.


\begin{table}[!t]
    \centering
    \caption{Ablation of training loss components and azimuthal boundary treatment.}
    \label{tab:loss_ablation}
    \resizebox{\columnwidth}{!}{
    \begin{tabular}{cccccc}
        \toprule
        $\mathcal{L}_{\mathrm{field}}$ &
        $\mathcal{L}_{\mathrm{sample}}$ &
        $\mathcal{L}_{\mathrm{struct}}$ &
        Boundary & MSE (dB) & SSIM (\%)\\
        \midrule
        \cmark & \xmark & \xmark & -- & -48.89 & 97.79\\
        \cmark & \cmark & \xmark & -- & -48.91 & 97.86\\
        \cmark & \xmark & \cmark & Periodic & -48.97 & 97.88\\
        \cmark & \cmark & \cmark & Standard & -49.02 & 97.91\\
        \cmark & \cmark & \cmark & Periodic & \textbf{-49.05} & \textbf{97.92}\\
        \bottomrule
    \end{tabular}}
\end{table}

Table~\ref{tab:loss_ablation} compares different combinations of the full-field MSE, sampling-point MSE, and multi-scale structural loss. Here, ``Standard'' and ``Periodic'' refer to the boundary treatments used when computing the structural loss. Incorporating structural supervision improves both numerical accuracy and structural similarity. With identical loss weights, adopting the azimuth-periodic structural loss further improves both MSE and SSIM. The combination of all three loss components  achieves the best reconstruction performance among the evaluated configurations.

\subsection{Generalization Across Array Sizes}

Changes in array size lead to variations in the beamwidth and sidelobe structure of the radiation pattern. In the proposed framework, such variations can be accommodated by constructing the physical template for the corresponding array configuration, while keeping the residual prediction network unchanged. We investigate this property by training TBRNet exclusively on radiation patterns generated from a $10\times10$ UPA and directly evaluating it on $8\times8$, $12\times12$, and $14\times14$ UPAs without retraining or fine-tuning.

For each array geometry, the nominal power pattern is constructed using the corresponding array parameters and subsequently adapted to the available sparse observations. Throughout this process, all parameters of the pretrained residual prediction network are kept fixed.

\begin{figure*}[!t]
    \centering
    \includegraphics[width=1\linewidth]{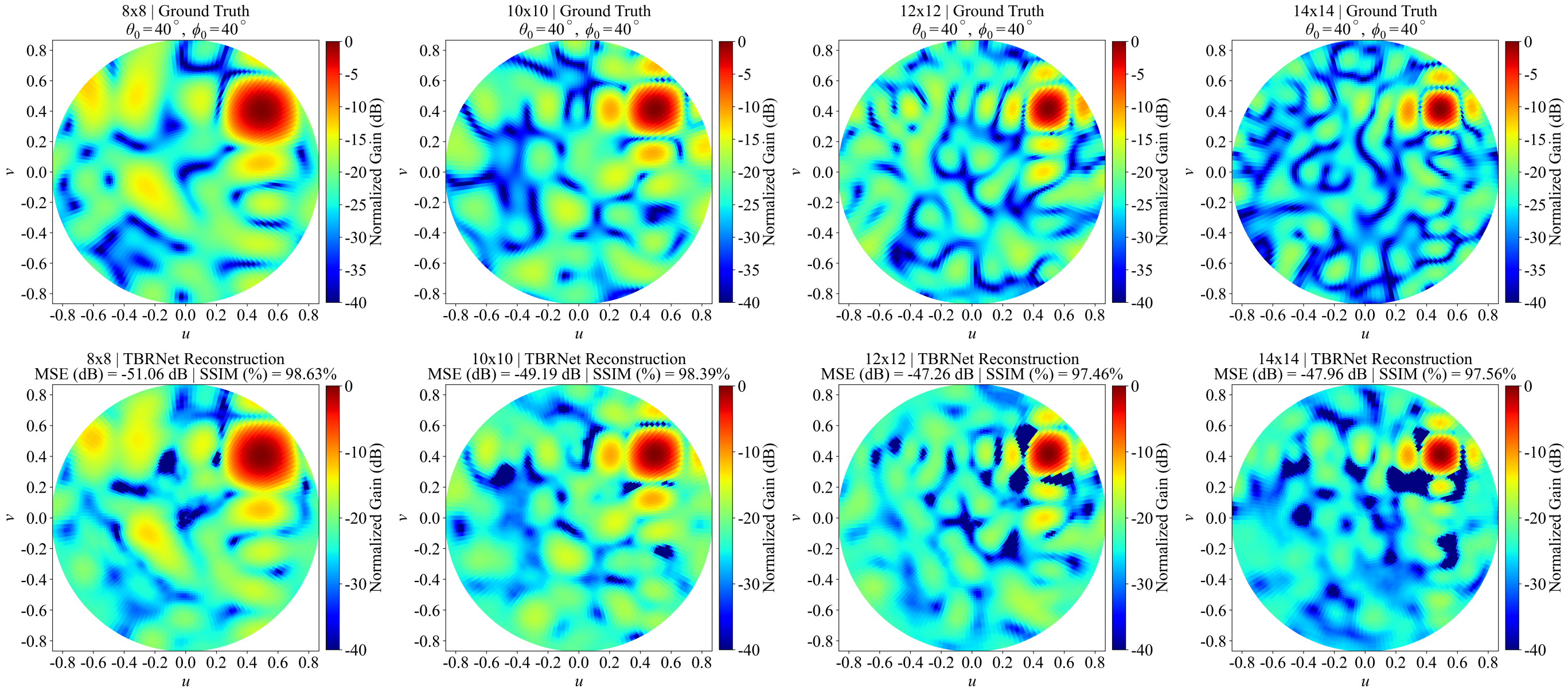}
    \caption{Representative antenna pattern reconstructions across different UPA sizes using TBRNet trained on $10\times10$ UPA data and evaluated without retraining.}
    \label{Fig:DifferentArraySizeComparisons}
\end{figure*}

\begin{table}[!t]
    \centering
    \caption{Reconstruction performance across different array sizes using a model trained on a $10\times10$ UPA.}
    \label{tab:array_generalization}
    \begin{tabular}{ccc}
        \toprule
        Array Size & MSE (dB) & SSIM (\%)\\
        \midrule
        $8\times8$ & -46.83 & 97.74\\
        $10\times10$ & -49.05 & 97.92\\
        $12\times12$ & -48.00 & 97.24\\
        $14\times14$ & -47.26 & 96.78\\
        \bottomrule
    \end{tabular}
\end{table}

Table~\ref{tab:array_generalization} shows that TBRNet maintains high reconstruction accuracy across all tested array sizes, achieving MSE values below $-46$ dB and SSIM values above $96\%$. Fig.~\ref{Fig:DifferentArraySizeComparisons} further illustrates representative reconstruction results. Despite the changes in beamwidth and sidelobe structure associated with different array sizes, the proposed method accurately recovers the dominant pattern structure and its spatial details.

These results highlight an advantage of the template--residual framework: array-dependent pattern structures are incorporated through the physical template rather than learned entirely by the neural network. This separation enables the trained residual predictor to be reused across different array sizes, providing an effective means of adapting to new array configurations without additional network training.

\subsection{Generalization Across Sampling Densities}

In practical antenna pattern measurements, the number of available observations may vary with observation geometry and mission constraints. We therefore investigate whether the proposed framework can accommodate different sampling densities without additional network training.

TBRNet, U-Net, and Voronoi-CNN are trained exclusively with $N_s=225$ observations and directly evaluated at different sampling densities without retraining or fine-tuning. Geometric + GPR is also included for comparison. To ensure consistent evaluation, all methods are tested on the same set of 1,000 radiation patterns. For each pattern, nested sampling sets are constructed such that the observations at a smaller sampling density are retained at every larger sampling density. At each sampling density, all compared methods receive exactly the same set of observation locations and the corresponding measured power values.

\begin{figure*}[!t]
    \centering
    \includegraphics[width=1\linewidth]{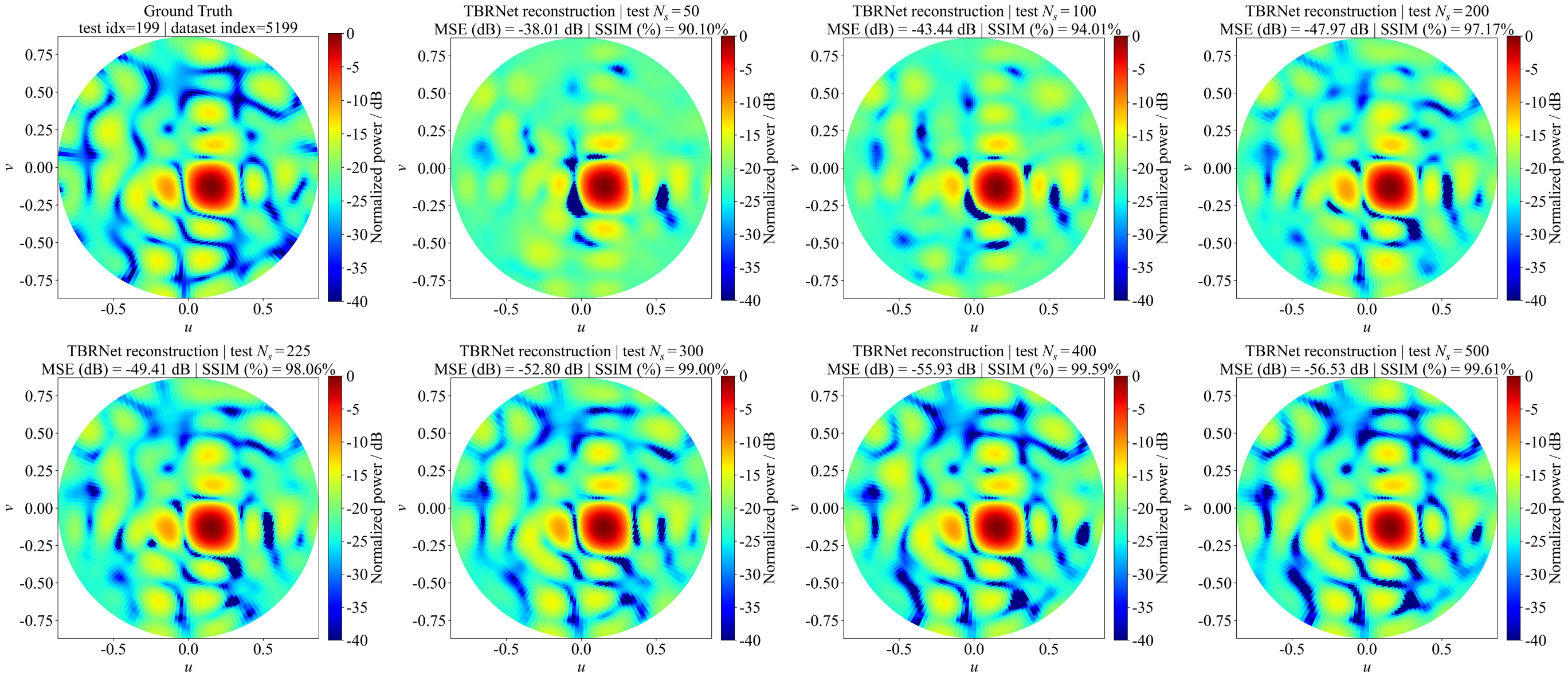}
    \caption{Representative antenna pattern reconstructions at different sampling densities, using TBRNet trained with $N_s=225$ observations.}
    \label{Fig:DifferentNsComparison}
\end{figure*}

Fig.~\ref{Fig:DifferentNsComparison} illustrates the reconstruction of the same radiation pattern with $N_s\in\{50,100,200,225,300,400,500\}$ observations. Even with only 50 observations, corresponding to approximately $0.46\%$ of the complete angular grid, TBRNet recovers the dominant pattern structure. As more observations become available, the reconstructed sidelobes and local pattern details progressively approach the ground truth.

\begin{figure}[!t]
    \centering
    \includegraphics[width=1\linewidth]{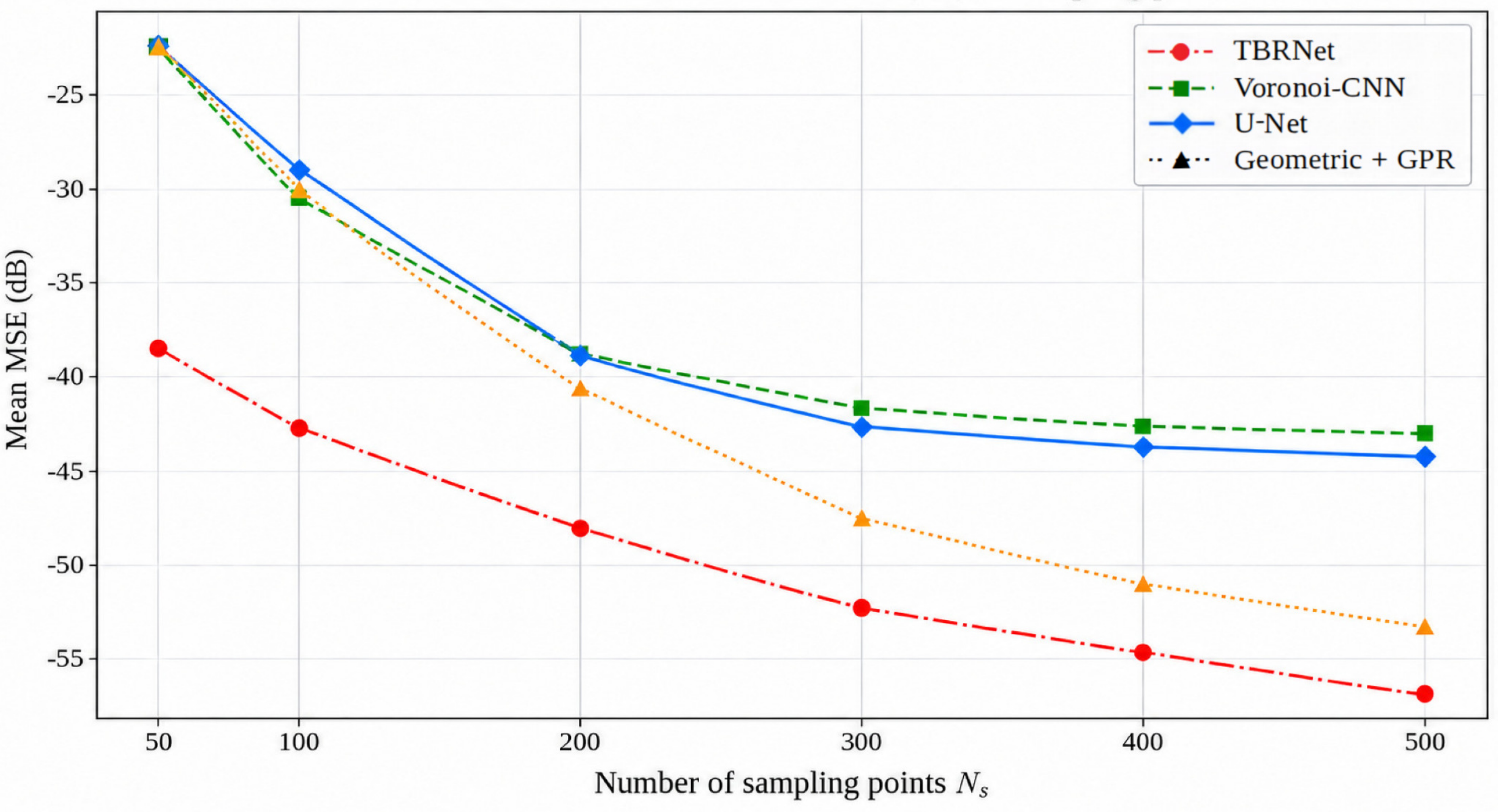}
    \caption{Average reconstruction MSE of different methods across sampling densities. All learning-based methods are trained with $N_s=225$ observations and evaluated without retraining.}
    \label{Fig:ComparisonMethodsByNs}
\end{figure}

Fig.~\ref{Fig:ComparisonMethodsByNs}  compares the average reconstruction MSE of different methods with $N_s\in\{50,100,200,300,400,500\}$. TBRNet consistently outperforms all competing methods across the evaluated sampling densities. Its average MSE decreases from $-38.68$ dB with 50 observations to $-56.37$ dB with 500 observations. This improvement demonstrates that the proposed framework can effectively exploit additional measurements even when the number of available observations substantially exceeds the sampling budget used for network training.

The ability to accommodate different sampling densities stems from the observation-adaptive nature of the proposed framework. The physical template is fitted to the currently available observations, while the sparse residual map and sampling mask allow the residual predictor to process varying numbers of observations without changing its input dimensions or network parameters. This flexibility allows TBRNet to maintain its reconstruction advantage under different measurement availability conditions using a single pretrained residual prediction network, without requiring additional sampling-specific training.

\section{Conclusion}
\label{sec:conclusion}
In this paper, we proposed TBRNet, an observation-adaptive template--residual framework for antenna radiation pattern reconstruction from sparse measurements. By fitting a low-dimensional parametric power pattern to sparse observations, TBRNet captures the dominant pattern structure and reformulates reconstruction as residual learning. The residual predictor further exploits azimuthal periodicity to recover spatial details beyond the fitted template.

Numerical results showed that TBRNet outperforms conventional and learning-based baselines. Ablation studies showed that introducing the physical template accounts for a substantial portion of the performance improvement, while observation-adaptive fitting and azimuth-periodic convolution provide additional gains. Moreover, a residual predictor trained on $10\times10$ UPAs can be directly applied to other tested array sizes and sampling densities without retraining. These results demonstrate the benefits of incorporating array-dependent physical knowledge into sparse antenna pattern reconstruction.

\bibliographystyle{IEEEtran}
\bibliography{TBRNet_bib}

\end{document}